%% file: findo_paper.tex
\documentclass[11pt,twocolumn]{article}

\usepackage[letterpaper,top=0.76in,bottom=0.78in,left=0.76in,right=0.76in]{geometry}
\usepackage{amsmath,amssymb}
\usepackage{booktabs}
\usepackage{graphicx}
\usepackage{float}
\usepackage{microtype}
\usepackage{xcolor}
\usepackage{enumitem}
\usepackage{array}
\usepackage{url}
\usepackage{hyperref}

\hypersetup{
  colorlinks=true,
  linkcolor=blue!55!black,
  citecolor=blue!55!black,
  urlcolor=blue!55!black
}
\graphicspath{{figures/}{paper/figures/}}
\setlist[itemize,enumerate]{nosep,leftmargin=*}
\newcommand{\findo}{\textnormal{\textsc{FinDO}}}

\title{\findo: A Point-in-Time Financial Decision Ontology\\
for Quantitative Research Agents}
\author{%
  Qiyang Chen\textsuperscript{1}\quad
  Ye Tao\textsuperscript{2}\quad
  Yan Liu\textsuperscript{2}\quad
  Guojun Xiong\textsuperscript{1}\\[0.4em]
  \normalsize\textsuperscript{1}\,Shanghai Jiao Tong University\qquad
  \normalsize\textsuperscript{2}\,Tsinghua University
}
\date{}

\begin{document}
\maketitle

\begin{abstract}
Quantitative research agents can automate factor generation and backtesting,
yet market data, hypotheses, failed experiments, and decisions are spread across
different tools. This fragmentation makes quantitative
research difficult to accumulate and evaluate consistently. We introduce
\findo, a point-in-time financial decision ontology that unifies market,
research, decision, and action objects in a shared financial world model.
\findo{} treats hypotheses, experiments, and prior knowledge as first-class
objects and places financial decisions within explicit information and action
boundaries. This gives research agents a common basis for testing economic
ideas, comparing strategies, and making decisions. We
evaluate its practical effectiveness under standardized execution
rules. Experiments in factor generation and stock selection show that
FinDO-guided search discovers simpler formulas with stronger
performance and that FinDO can improve portfolio returns after trading costs.
These results demonstrate how a structured financial world model can turn
historical research evidence into better decisions across the quantitative
research workflow.
\end{abstract}

\section{Introduction}

\begin{figure*}[t]
  \centering
  \includegraphics[width=\textwidth]{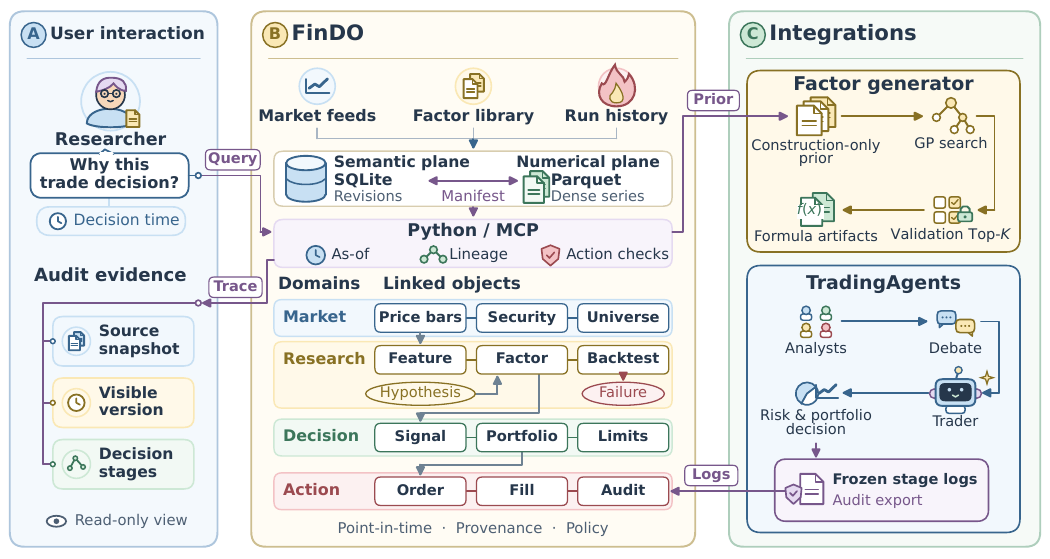}
  \caption{Overview of \findo.
  (A) A researcher traces a trade decision by retrieving source snapshots,
  visible revisions, and decision stages for a chosen decision time.
  (B) A versioned manifest links the semantic and numerical stores. Python
  and MCP expose queries and action checks across four financial domains.
  (C) A factor generator uses construction-period evidence during search,
  and the audit adapter imports frozen TradingAgents logs after the native
  workflow completes.}
  \label{fig:four-worlds}
\end{figure*}

When we talk about quantitative research agents, we typically envision systems that iteratively formulate hypotheses about market behavior, develop and evaluate corresponding factors, and decide whether to refine or discard them. Genetic
programming and language-model agents already automate parts of this loop
\cite{alphagen,alphaforge,alphabench,rdagent}. The persistent evidence needed for
the next decision is often spread across data exports, code, experiment logs,
and model responses. The agent should
determine when a data version became available, which formulas reflect
similar exposures, and why a prior decision was made.

Consider a factor that was rejected despite predictive IC because turnover
erased its return. Reusing the experiment requires the original formula and
hypothesis, the panel and horizon, the trading assumptions, and the failure
reason. If the evidence is later corrected, reconstructing the original
decision requires the earlier version. The same separation between semantics,
time, and numerical evidence also matters before execution. When highly similar 
factors are scored independently, a portfolio ranking model may count the same 
signal multiple times, thereby overestimating its importance.

We introduce \findo{} (Financial Decision Ontology), a structured financial 
world model that tracks changes over time and supports queries and actions. 
The ontology
organizes experiment memory across four domains and connects each record to
its underlying observations. Existing computational tools continue to handle 
factor search, backtesting, and portfolio allocation. They retrieve relevant 
information from the ontology and store their results using consistent data 
structures and time references.
Figure~\ref{fig:four-worlds} shows how these contracts support both historical
decision review and the use of prior evidence in a new search. We examine
when this design improves downstream performance and which benefits can be
recovered by numerical controls.

In summary, our contributions are as follows:

\noindent\textbf{Financial Decision Ontology.}
FinDO integrates market data, research, decisions, and actions within a unified
schema. It records when evidence became available and retains earlier
versions so that agents can reconstruct what was known at a given time.

\noindent\textbf{Hypotheses and Negative Knowledge.}
FinDO treats hypotheses, experiments, and failure reasons as first-class
objects. Agents can query what was tested, under which conditions, and why
an earlier attempt failed before deciding whether to explore it again.

\noindent\textbf{End-to-End Decision Lineage.}
FinDO links source data and factors to strategies, orders, and portfolio
outcomes. Researchers can follow these links from an outcome back to the
signals, inputs, and assumptions behind the original decision.

\section{Related Work}

\paragraph{Research automation.}
AlphaGen studies reinforcement learning for synergistic alpha collections,
AlphaForge combines a learned generator with dynamic weighting, and AlphaBench
provides a benchmark for factor generation, evaluation, and search \cite{alphagen,alphaforge,alphabench}.
Qlib and R\&D-Agent-Quant provide broader research infrastructure
\cite{qlib,rdagent}. \findo{} supplies persistent evidence to existing engines.
Our search experiments use the GP implementations distributed with AlphaGen
and AlphaForge. We also test portability with DEAP genetic programming
and Optuna's tree-structured Parzen estimator \cite{deap,optuna}.
Our experiments use the GP implementations provided by AlphaGen and AlphaForge, 
rather than their full learning-based models. The adaptive operator policy uses
Thompson sampling \cite{thompson} to select search operations. Relationships among past 
experiments determine which feedback is reused and how much weight it receives. 
Our focus is on using this historical feedback to guide factor search, rather 
than developing a new bandit algorithm.

\paragraph{Agent memory and ontology tools.}
Financial agents use memory, reflection, and tool calls
\cite{finmem,finagent,react}. EvoOntology separates schema, content, and runtime
tools, and learns ontology edits from data-agent trajectories with paired
validation \cite{evoontology}. \findo{} uses a related interface separation
for a different lifecycle. Its revisions support dated evidence, corrections,
and historical decision replay in quantitative workflows. FIBO supplies
formal financial concepts, PROV-O supplies a general provenance vocabulary,
and Zep demonstrates temporal graph memory for agents \cite{fibo,prov-o,zep}.
Operational ontology designs connect links to functions and actions
\cite{palantir}. \findo{} brings these concerns together around quantitative
evidence and decision-time access.

\section{The \findo{} Architecture}
\label{sec:architecture}

\subsection{Technical Layers and Financial Domains}

The middle panel of Figure~\ref{fig:four-worlds} shows how the four financial
domains share evidence stores and interfaces. The \emph{schema} declares
object types, required properties, and permitted links. The \emph{content}
stores typed objects, relations, versions, and evidence in SQLite. The
\emph{interface} allows agents to query structured financial data and perform 
authorized operations through Python APIs and an MCP service.

The four financial domains share these technical layers. \emph{Market}
objects describe securities, companies, universes, and events.
\emph{Research} objects include datasets, features, economic concepts,
hypotheses, formulas, runs, and failure reasons. \emph{Decision} objects
describe forecasts, signals, strategies, portfolios, and constraints.
\emph{Action} objects specify which changes can occur and what evidence should
accompany them. The schema links these domains so that an authorized action
can point back to the portfolio, signal, experiment, and data version that
motivated it.

\subsection{Semantic and Numerical Planes}

SQLite stores compact evidence summaries, typed links, and immutable revisions.
Parquet files store numerical data such as factor exposures, forecasts, portfolio positions, and
returns. A versioned manifest identifies the semantic owner, as-of time,
dataset version, schema, and content hash of a numerical artifact. For
example, a backtest can expose an IC estimate together with its horizon,
panel, and cost assumptions. A later research task can also retrieve the
underlying observations if its time and access scope permit.

Hypotheses and failures remain queryable alongside successful runs.
When a factor is rejected due to high turnover, FinDO records the transaction 
cost assumptions and evaluation horizon, helping researchers distinguish 
excessive trading costs from poor predictive performance. Frequently used 
factor paths are materialized as lineage cards.
The dependency index records the entities and edges on each path. A local
change invalidates the affected cards, while a shared dataset change
propagates to all dependent cards.

\subsection{Point-in-Time Queries and Governed Actions}

Let \(r\) be a revision, \(k(r)\) its knowledge time, and
\([v^-(r),v^+(r)]\) its effective interval. At query time \(t\),
\begin{equation}
  \operatorname{visible}(r,t)
  = [k(r)\leq t]\land[v^-(r)\leq t\leq v^+(r)].
  \label{eq:visibility}
\end{equation}
Corrections are stored as new revisions rather than replacing existing records. SQLite triggers block edits to the archive,
and a per-entity hash chain and an exportable archive root support integrity
checks. A corrected record can therefore be reconstructed as it was known both before
and after the correction. Among eligible revisions,
the as-of query selects the most recent recorded revision, since the visibility condition alone
does not guarantee a unique result.

For a rejected factor, \texttt{get\_factor\_lineage} returns links to its
inputs, runs, and recorded failures. An as-of entity query recovers the
visible revision, and \texttt{known\_at} retrieves eligible numerical
observations. These interfaces separate graph traversal from historical
visibility. An action adds typed inputs, preconditions, authorization,
side effects, and an idempotency record.

\section{Downstream Methods and Evaluation}
\label{sec:evaluation}

\begin{figure}[htbp]
  \centering
  \includegraphics[width=\columnwidth]{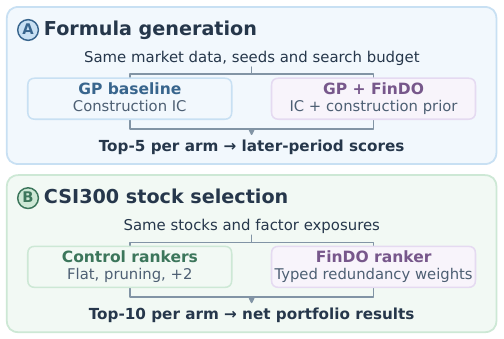}
  \caption{Controlled interfaces. (A) A fixed-prior configuration adds
  construction evidence under shared validation and evaluation rules.
  (B) Rankers vary factor weights or filters under common execution and
  trading costs. Trial-memory guidance additionally conditions operator
  choices on completed construction trials.}
  \label{fig:experiment-flow}
\end{figure}

We evaluate FinDO in three settings: factor search, portfolio construction, 
and historical decision reconstruction. These experiments assess factor 
quality, net portfolio returns, and replay accuracy, respectively. 
Figure~\ref{fig:experiment-flow} illustrates the fixed-prior search and 
portfolio experiments, while the trial-memory approach is described below.

\subsection{Formula Search with Trial Memory}
\label{sec:integration-methods}

The persistent archive contains 5,861 formulas from AlphaBench \cite{alphabench}, 17,583
split-specific evidence records, and 101,381 typed relations. Fixed-prior
adapters read only construction evidence from this archive. The trial-memory
adapter instead builds an experiment-local graph of parent formulas,
operations, children, and construction outcomes. It records both parents
of a crossover. This approach enables research agents to leverage relationships 
among past experiments to guide future factor search.

The reward is one when a valid child improves construction IC over its
best parent by more than $10^{-6}$, and zero otherwise. Thompson sampling selects a GP
operation using global feedback and completed trials related to the
parent's ancestry. Feedback becomes visible only after evaluation.

The paired AlphaGen GP experiment uses matched randomization, 64 individuals,
and four generations: 256 proposal slots per arm and seed. The operator-policy
arms share the initial population, 78-function grammar, six market fields,
14 constants, tournament selection, and construction-IC fitness.
The intervention changes operator allocation. The 20 highest-fitness
valid candidates enter validation, where a shared utility selects five
formulas. The baseline follows the original operator selection probabilities provided by AlphaGen.
We use four controls: uniform, global-feedback, recent-feedback, and random-neighbor.
These controls examine different aspects of adaptative operator selection. Exact randomization
settings are recorded in the companion artifact.

A separate numerical quality-prior control uses 5,861 historical
construction examples, a 512-feature syntax representation, and 128
extremely randomized trees. It mixes measured construction quality and
predicted quality with weights 0.75 and 0.25. It is a strong integration
control, not an information- or objective-matched relation ablation.
Fixed historical priors and their matched flat learners are evaluated
with DEAP and Optuna.

\subsection{Data, Selection, and Metrics}
\label{sec:gp-splits}

The retrospective A-share panel contains 20 stocks and 2,846 dates.
Construction runs from 5 January 2015 to 30 December 2022, validation
from 3 January 2023 to 31 December 2024, and evaluation
from 2 January 2025 to 17 August 2026. Labels use each stock's next 20 trading
observations. Accordingly, we remove labels whose endpoints cross the construction
or validation boundary, leaving 1,927 construction, 464 validation, and
393 evaluation signal dates. However, trailing operators may still use earlier
observations. In addition, both arms align VWAP to the OHLC adjustment basis.
These steps remove cross-split labels and a price-field inconsistency, but they do
not reconstruct historical vendor adjustment vintages or formula creation
times. The outcome window was also inspected during prior project work.

We select the final five factors using a shared validation score that combines 
predictive strength, stability, and ranking performance:
\begin{equation}
\begin{split}
 U(f)={}&.45\tanh(|\mathrm{IC}_{v}|/.03)\\
       &+.35\tanh(|\mathrm{ICIR}_{v}|/.3)\\
       &+.20\tanh(|\mathrm{RankIC}_{v}|/.03).
\end{split}
\label{eq:selection}
\end{equation}
Eligible formulas need at least 80\% validation coverage and IC-date
support. Ties are resolved by expression order. The selected expressions
and signs $s_f=\operatorname{sign}(\mathrm{IC}_{v}(f))$ are frozen before
evaluation.

The collection signal is $z_{i,t}=\frac{1}{5}\sum_f s_f
\operatorname{zscore}_i(f_{i,t})$. Exposures are standardized within each daily cross-section, with
missing or constant exposures contributing zero. ICIR and RankICIR
are computed without annualization. All paired evaluations use
393 valid dates. Unlike the fixed-prior experiments, which report
mean absolute metrics for individual factors, these results
evaluate signed combined signals.

We first average results within each seed and then resample the paired
differences 5,000 times to estimate confidence intervals. These intervals
capture variability across search seeds on a single market path.
For statistical testing, we use two-sided Wilcoxon tests with Holm
correction across 204 comparisons, covering 17 lineage-versus-control
contrasts in total across two search engines, three combiners, and
four metrics. We present the main findings here, with complete results
provided in the accompanying artifact.

\subsection{Cost-Aware Stock Selection}

The stock experiment uses 5,612 executable factors and 25 approximately
monthly signal dates from 3 January 2023 through 26 December 2024. Each
date has 300 contemporaneous CSI300 members. All arms rank the same
exposures using the same construction orientation and reliability.
Let $w_f$ be the construction reliability of factor $f$. The typed ranker
uses
\begin{equation}
 w_f^{\mathrm{typed}}=\frac{w_f}{\sqrt{n_{\mathrm{sig}}}\,n_{\mathrm{fam}}^{0.25}},
 \label{eq:redundancy}
\end{equation}
where $n_{\mathrm{sig}}$ counts formulas sharing the concept, field, and
operator signature, and $n_{\mathrm{fam}}$ counts the exact formula family.
This discounts repeated expressions of similar evidence.

We compare FinDO with four baselines: reliability-weighted flat
aggregation, the top 512 construction factors, exact-family balancing,
and numerical correlation pruning. The primary baseline is correlation
pruning, which retains up to 128 of the top 512 factors and excludes
candidates whose absolute cross-sectional correlation with any retained
factor exceeds 0.90 on the same date.

All methods use the same trading engine, selecting ten stocks for long
positions with a target gross exposure of 99.5\%. Trades are executed
at the next market open, and all positions are liquidated at the final
exit. Trading costs include a commission of 3 basis points and slippage
of 5 basis points per side, plus a 5-basis-point stamp duty on sales.
We use the accounting framework from Agentic Trading Lab
\cite{agentictradinglab} to calculate net returns. 

For statistical analysis, we use a paired circular moving-block
bootstrap with three holding periods per block and apply Holm
correction across four comparisons. The evaluation window and
available formula inventory are retrospective.

\section{Downstream Results}
\label{sec:downstream-results}

\subsection{Formula Search with Trial-Lineage Memory}
\label{sec:purged-results}

\input{reproducibility/completeness_20261115/table_collection.tex}

Compared with ordinary GP, the lineage-guided Top-5 signal improves RankIC from 0.037535 to
0.049174 and RankICIR from 0.130731 to 0.172113, corresponding to gains of
31.01\% and 31.65\%, respectively (Table~\ref{tab:lineage-collection}).
The paired 95\% confidence intervals for the differences are $[0.00702,0.01618]$ and
$[0.02498,0.05786]$ with Holm-adjusted $p$-values over the full collection
analysis of 0.0101 and 0.0143. In contrast, Pearson IC and ICIR show little change.

\begin{figure}[tb]
 \centering
 \includegraphics[width=\columnwidth]{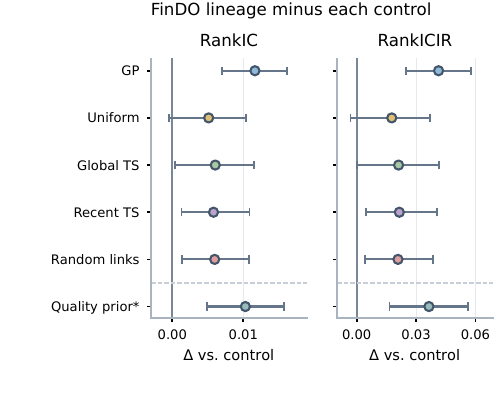}
 \caption{FinDO lineage minus each control under matched randomization.
 Dots show mean differences and bars paired 95\% bootstrap intervals.
 Positive values favor lineage guidance. Random links preserves the
 local weight budget but randomizes eligible past events.
 The starred quality prior additionally changes the objective and uses
 historical examples. Intervals are not multiplicity-adjusted.}
 \label{fig:main-results}
\end{figure}

Lineage guidance achieves higher rank-metric means than four operator-policy controls and quality-prior baseline
(Figure~\ref{fig:main-results}).
However, the differences against the operator-policy controls are not significant 
after Holm correction. Pearson IC and ICIR remain broadly comparable across methods.

The collection analysis uses previously selected formulas. On the same market 
window, the paired AlphaForge GP experiment also shows improvements in ranking metrics, 
although the gains are smaller than those with AlphaGen. The magnitude of these 
improvements varies across factor combination methods. 
Together, these results demonstrate the potential of search-memory guidance to improve factor search.

\subsection{Search with Matched History}
\label{sec:search-followups}

The DEAP and Optuna adapters use engine-specific formula grammars.
Within each engine, the arms share the same grammar, paired randomization,
construction and validation splits, and Top-5 selection rule. We test 64
and 128 proposals per seed and arm. The guided arms add the typed ridge
prior, weighted by 0.02, to construction IC. A matched-history control fits a ridge
model to formula syntax with the same 5,861 construction examples,
894-feature budget, regularization, and prior weight as the typed model.

\input{reproducibility/completeness_20261115/table_deap.tex}

At 128 proposals, all four DEAP quality point estimates rise
(Table~\ref{tab:deap-search}). Absolute RankIC and RankICIR improve
by 16.08\% and 17.51\%, and mean function calls fall by 44.6\%.
The matched flat prior reaches an absolute RankIC of 0.04018 with 2.867
calls per formula, compared with 0.03890 and 1.907 for \findo{}.
Optuna at the same budget gains 2.58\% and 2.72\% on the two absolute rank
metrics relative to no prior.

We further evaluate FinDO on the full AlphaForge cohort and 30 U.S. stocks. 
The results show improvements in some absolute ranking metrics, 
while Pearson IC may decline slightly and signal directions may reverse 
across markets.

\subsection{Cost-Aware Stock Selection}

\begin{figure*}[t]
  \centering
  \includegraphics[width=\textwidth]{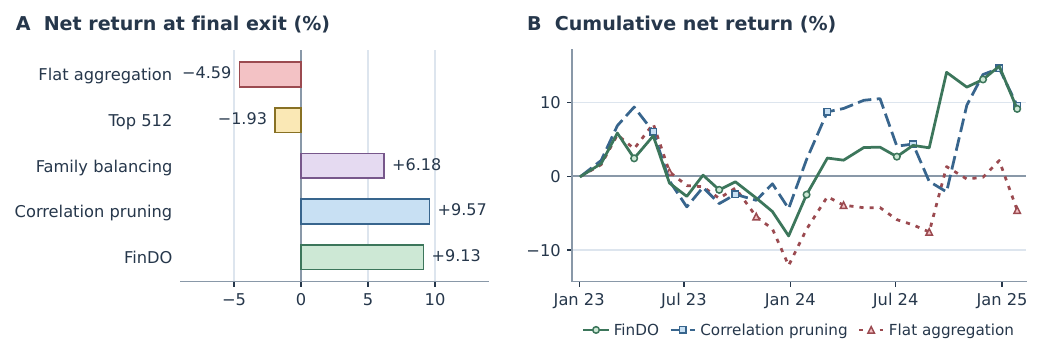}
  \caption{Cost-aware CSI300 stock selection under common execution.
  (A) Net total returns for all five methods. (B) Compounded net returns
  for flat aggregation, correlation pruning, and \findo{} at the 25
  holding-period endpoints, from the first execution on 4 January 2023
  through final liquidation on 27 January 2025.}
  \label{fig:stock-results}
\end{figure*}

\begin{table}[t]
\centering
\small
\setlength{\tabcolsep}{4pt}
\caption{CSI300 Top-10 stock selection under common execution and costs.
The prespecified primary control is correlation pruning.}
\label{tab:cost-aware-selection}
\begin{tabular}{@{}lrrr@{}}
\toprule
Method & Net return & Sharpe & Max.\ DD \\
\midrule
Flat-all & $-4.59\%$ & $-0.036$ & $-24.06\%$ \\
Top-512 & $-1.93\%$ & $0.047$ & $-24.12\%$ \\
Family-balanced & $6.18\%$ & $0.257$ & $-22.19\%$ \\
Correlation-pruned & $9.57\%$ & $0.317$ & $-23.27\%$ \\
\findo{} & $9.13\%$ & $0.334$ & $-19.83\%$ \\
\bottomrule
\end{tabular}
\end{table}

Figure~\ref{fig:stock-results} shows terminal returns and the main portfolio
paths. \findo{} achieves a net return of 9.13\%, outperforming flat aggregation (\(-4.59\%\)) by 13.72 percentage points 
(Table~\ref{tab:cost-aware-selection}). The mean
holding-period advantage over flat aggregation is 0.534 percentage points (paired 95\% interval
\([0.165,0.865]\) pp, Holm-adjusted \(p=0.0184\)). 

Correlation pruning achieves a net return of 9.57\%,
while \findo{} delivers a higher Sharpe ratio, a smaller
maximum drawdown, and lower turnover and trading costs.
The paired 95\% CI for the holding-period return difference
between the two methods is $[-1.448, 1.424]$ pp.

Flat aggregation may overemphasize correlated factors, while 
family balancing and correlation pruning reduce redundancy. 
FinDO further provides interpretable factor weights based on 
structural relationships. Its mean holding-period advantage 
over flat aggregation remains between 0.440 and 0.662 percentage points 
when any single quarter is excluded. Under Qlib's TopkDropout 
rule \cite{qlib}, \findo{} achieves a net return of 
20.03\%, compared with 17.09\% for correlation pruning, 
using the same trading dates and accounting engine.

\paragraph{Trading-policy sensitivity.}
We further evaluate FinDO with FinRL PPO, achieving a net return
of 33.09\%, compared with 31.91\% for correlation pruning and
33.11\% for flat evidence. Performance rankings vary under
different price-availability settings.

\section{System Validation and Agent Audit}
\label{sec:systems}

\subsection{Historical Replay and Lineage Access}

Revision-aware queries reconstruct all 23,444 tested factor--cutoff cases
from 17,583 revisions. In contrast, a latest-value-only representation correctly reconstructs only
50\% of these cases. The materialized view preserves exact query answers and reduces
median hot-read latency from 0.3680\,ms to 0.0491\,ms. Median single-factor
refresh is 6.6236\,ms versus 3420.9912\,ms for a full rebuild. An unrelated
update invalidates zero cards, and a shared dataset update invalidates
all 5,861 dependent cards. These tests measure temporal correctness and
the cost of maintaining the graph's read views.

\subsection{Correction-Aware Replay of TradingAgents}
\label{sec:tradingagents-audit}

The adapter imports 94 completed TradingAgents decisions across 25 dates
\cite{tradingagents}. It registers six populated stages per decision as
typed evidence with timestamps, role, payload hash, and dependencies.
All 94 ratings and 564 stage payloads are preserved. We evaluate the audit using four metrics. Trace measures
the number of correctly reconstructed decisions, while Detect and Locate count fault detection
and localization. Replay evaluates cases returning
both the original and corrected stage at their respective query times.
The evaluation includes 188 fault cases, with two injected faults per decision.

\begin{table}[t]
\centering
\small
\setlength{\tabcolsep}{3.8pt}
\caption{Automated audit checks on frozen TradingAgents records. The SQL
comparator stores a single version per stage.}
\label{tab:tradingagents-control-plane}
\begin{tabular}{@{}lrrrr@{}}
\toprule
Store & Trace & Detect & Locate & Replay \\
\midrule
Native files & 94/94 & 0/188 & 0/188 & 0/94 \\
Hashed JSON & 94/94 & 188/188 & 94/188 & 0/94 \\
Transactional SQL & 94/94 & 188/188 & 188/188 & 0/94 \\
\findo{} & 94/94 & 188/188 & 188/188 & 94/94 \\
\bottomrule
\end{tabular}
\end{table}

We compare native files with an audit adapter, content-addressed JSON,
transactional SQL with foreign keys and append-only triggers, and the
versioned \findo{} graph. Each representation undergoes 683 automated
checks. All four reconstruct the traces and cross-decision dependencies.
SQL and \findo{} detect and localize all tested tampering. In the
correction test, \findo{} returns the original stage at \(t_0\) and the
corrected stage at \(t_1\) in all 94 cases
(Table~\ref{tab:tradingagents-control-plane}).
A relational store can provide the same replay if it implements the
version and visibility contract. The contribution here is integrating
that contract with typed financial entities, signals, and evidence.

\section{Discussion and Limitations}
\label{sec:limitations}

FinDO improves factor ranking, reduces redundant signals, and enables 
accurate historical decision replay. However, simpler numerical methods 
achieve comparable results in some settings. Performance varies across 
markets, while retrospective data and incomplete historical records 
limit broader conclusions. The current experiments focus on specific research 
and trading workflows. Future work will explore broader market validation and 
more complete historical data.

\section{Conclusion}
\label{sec:conclusion}

\findo{} integrates market data, research, decisions, and actions within a 
unified financial ontology. In factor search, trial-lineage feedback improves 
RankIC and RankICIR over standard GP, while fixed-prior guidance helps identify 
simpler formulas. For portfolio construction, FinDO reduces factor redundancy 
and improves net returns over flat aggregation, achieving results comparable 
to correlation pruning. It also enables accurate reconstruction of historical 
agent decisions. Overall, these results demonstrate how structured research 
evidence can support factor discovery, portfolio construction, and decision-making 
in quantitative research.

\clearpage
\begingroup
\small
\raggedright

\endgroup

\end{document}

%% file: reproducibility/completeness_20261115/table_collection.tex
\begin{table}[t]
\centering\small
\setlength{\tabcolsep}{4pt}
\caption{Signed quality of validation-selected Top-5 combined signals. All arms use paired AlphaGen GP runs and the same equal-weight combiner. The quality-prior control also changes the search objective.}
\label{tab:lineage-collection}
\begin{tabular}{@{}lrrr@{}}
\toprule
Metric & GP & \findo{} lineage & Quality prior \\
\midrule
IC & 0.031001 & 0.031206 & 0.032043 \\
ICIR & 0.167252 & 0.164554 & 0.177148 \\
RankIC & 0.037535 & 0.049174 & 0.038886 \\
RankICIR & 0.130731 & 0.172113 & 0.135593 \\
\bottomrule
\end{tabular}
\end{table}

%% file: reproducibility/completeness_20261115/table_deap.tex
\begin{table}[t]
\centering\small
\setlength{\tabcolsep}{4pt}
\caption{DEAP Top-5 individual-factor quality under paired runs with 128 proposals per arm and run. The matched flat prior uses the same construction examples and feature budget as the typed prior.}
\label{tab:deap-search}
\begin{tabular}{@{}lrrr@{}}
\toprule
Metric & No prior & Flat prior & Typed prior \\
\midrule
$|\mathrm{IC}|$ & 0.02909 & 0.03046 & 0.03101 \\
$|\mathrm{ICIR}|$ & 0.15725 & 0.17144 & 0.17211 \\
$|\mathrm{RankIC}|$ & 0.03351 & 0.04018 & 0.03890 \\
$|\mathrm{RankICIR}|$ & 0.11793 & 0.14148 & 0.13858 \\
Calls & 3.44000 & 2.86667 & 1.90667 \\
\bottomrule
\end{tabular}
\end{table}

%% file: findo_paper.bbl
\begin{thebibliography}{99}
\setlength{\itemsep}{2pt}

\bibitem{alphagen}
S. Yu, H. Xue, X. Ao, F. Pan, J. He, D. Tu, and Q. He.
\newblock Generating synergistic formulaic alpha collections via reinforcement
learning.
\newblock In \emph{Proceedings of the 29th ACM SIGKDD Conference on Knowledge
Discovery and Data Mining}, 2023. DOI: 10.1145/3580305.3599831.

\bibitem{alphaforge}
H. Shi, W. Song, X. Zhang, J. Shi, C. Luo, X. Ao, H. Arian, and L. Seco.
\newblock AlphaForge: A framework to mine and dynamically combine formulaic alpha
factors.
\newblock In \emph{Proceedings of the AAAI Conference on Artificial Intelligence},
2025. \url{https://ojs.aaai.org/index.php/AAAI/article/view/33365}.

\bibitem{alphabench}
H. Luo, H. Ko, J. Chen, D. Sun, Y. Zhang, and C. Liu.
\newblock AlphaBench: Benchmarking large language models in formulaic alpha factor
mining.
\newblock In \emph{International Conference on Learning Representations}, 2026.
\url{https://alphabench.cc/}.

\bibitem{qlib}
X. Yang, W. Liu, D. Zhou, et al.
\newblock Qlib: An AI-oriented quantitative investment platform.
\newblock arXiv:2009.11189, 2020.

\bibitem{rdagent}
Y. Li, X. Yang, X. Yang, M. Xu, X. Wang, W. Liu, and J. Bian.
\newblock R\&D-Agent-Quant: A multi-agent framework for data-centric factors and
model joint optimization.
\newblock arXiv:2505.15155, 2025.

\bibitem{finmem}
Y. Yu, H. Li, Z. Chen, et al.
\newblock FinMem: A performance-enhanced LLM trading agent with layered memory and
character design.
\newblock arXiv:2311.13743, 2023.

\bibitem{finagent}
W. Zhang, L. Zhao, H. Xia, et al.
\newblock A multimodal foundation agent for financial trading: Tool-augmented,
diversified, and generalist.
\newblock In \emph{KDD}, 2024; arXiv:2402.18485.

\bibitem{aihedgefund}
V. Singh and contributors.
\newblock AI Hedge Fund: LLM investor agents and quantitative alpha models.
\newblock GitHub repository, version 2.6.3, commit \texttt{d3a2b6b2}, 2026.
\url{https://github.com/virattt/ai-hedge-fund}.

\bibitem{agentictradinglab}
Open Finance Lab contributors.
\newblock Agentic Trading Lab: An open-source experimental platform for
LLM-powered trading agents.
\newblock GitHub repository, commit
\texttt{5a49d00a963e99b94b6c559d08a74cb03e1e3da2}, 2026.
\url{https://github.com/Open-Finance-Lab/AgenticTrading}.

\bibitem{tradingagents}
Tauric Research contributors.
\newblock TradingAgents: Multi-agents LLM financial trading framework.
\newblock GitHub repository, version 0.7.1, commit
\texttt{c4544913a14ed3df5}\allowbreak
\texttt{f1ed7b9e8483270ce20682a}, 2026.
\url{https://github.com/TauricResearch/TradingAgents}.

\bibitem{react}
S. Yao, J. Zhao, D. Yu, et al.
\newblock ReAct: Synergizing reasoning and acting in language models.
\newblock In \emph{ICLR}, 2023.

\bibitem{evoontology}
M. Chong, S. Zhang, J. Fan, and X. Du.
\newblock EvoOntology: A self-evolving ontology layer for data agents.
\newblock arXiv:2609.15779v2, 2026.
\url{https://arxiv.org/abs/2609.15779v2}.

\bibitem{fibo}
M. G. Bennett.
\newblock Reuse of semantics in business applications.
\newblock CEUR Workshop Proceedings, vol.~1301, 2014.
\url{https://ceur-ws.org/Vol-1301/ontocomodise2014_7.pdf}.

\bibitem{zep}
P. Rasmussen, P. Paliychuk, T. Beauvais, J. Ryan, and D. Chalef.
\newblock Zep: A temporal knowledge graph architecture for agent memory.
\newblock arXiv:2501.13956, 2025.
\url{https://arxiv.org/abs/2501.13956}.

\bibitem{prov-o}
W3C.
\newblock PROV-O: The PROV ontology.
\newblock W3C Recommendation, 2013. \url{https://www.w3.org/TR/prov-o/}.

\bibitem{palantir}
Palantir Technologies.
\newblock Ontology overview and the ontology system.
\newblock Foundry Documentation, accessed 2026.

\bibitem{deap}
F.-A. Fortin, F.-M. De Rainville, M.-A. Gardner, M. Parizeau, and C. Gagné.
\newblock DEAP: Evolutionary algorithms made easy.
\newblock \emph{Journal of Machine Learning Research}, 13:2171--2175, 2012.
\url{https://www.jmlr.org/papers/v13/fortin12a.html}.

\bibitem{optuna}
T. Akiba, S. Sano, T. Yanase, T. Ohta, and M. Koyama.
\newblock Optuna: A next-generation hyperparameter optimization framework.
\newblock In \emph{ACM SIGKDD Conference on Knowledge Discovery and Data
Mining}, 2019. DOI: 10.1145/3292500.3330701.

\bibitem{finrl}
X.-Y. Liu, H. Yang, J. Gao, and C. D. Wang.
\newblock FinRL: Deep reinforcement learning framework to automate trading
in quantitative finance.
\newblock In \emph{ACM International Conference on AI in Finance}, 2021.
DOI: 10.1145/3490354.3494366.


\bibitem{thompson}
S. Agrawal and N. Goyal.
\newblock Analysis of Thompson sampling for the multi-armed bandit problem.
\newblock In \emph{Conference on Learning Theory}, PMLR 23:39.1--39.26, 2012.
\url{https://proceedings.mlr.press/v23/agrawal12.html}.

\end{thebibliography}
